\documentclass[11pt]{article}
\usepackage[letterpaper,margin=1in]{geometry}
\usepackage[numbers,sort&compress]{natbib}
\usepackage{amsmath,amssymb,amsthm}
\usepackage[hidelinks]{hyperref}
\newtheorem{theorem}{Theorem}
\newtheorem{corollary}[theorem]{Corollary}
\newtheorem{proposition}[theorem]{Proposition}
\newtheorem{lemma}[theorem]{Lemma}
\theoremstyle{remark}

\newcommand{\C}{\mathbb{C}}
\newcommand{\R}{\mathbb{R}}
\newcommand{\Ha}{\mathbb{H}}
\newcommand{\dg}{^{\dagger}}
\newcommand{\tl}{\operatorname{tl}}
\newcommand{\tr}{\operatorname{tr}}
\newcommand{\Rea}{\operatorname{Re}}
\newcommand{\ip}[2]{\langle #1,#2\rangle}
\newcommand{\Tdown}{T^{\downarrow}}
\newcommand{\units}{\mathcal U}
\begin{document}

\title{Rank-two scalar compressions and the dimension threshold for a correctable qubit}
\author{Bowei Liu\\[0.35em]
  {\small Department of Physics, Princeton University, Princeton, New Jersey 08544, USA}\\[0.15em]
  {\small\href{mailto:boweil@princeton.edu}{boweil@princeton.edu}}}
\date{}
\maketitle
\begin{abstract}
How many independent noise constraints can an \(n\)-level quantum system support while still guaranteeing a perfectly correctable qubit? We prove that any \(m\) Hermitian matrices of size \(n\) have a common two-dimensional subspace on which their compressions are scalar whenever \(n\ge m+2\). This is sharp. For a quantum channel, the relevant dimension counts the independent pairwise products of its Kraus operators. If their span has dimension at most \(n-1\), an encoded qubit can be recovered exactly. Complete dephasing shows that dimension \(n\) can already destroy every such code. The theorem determines the lower quantum Tur\'an number for rank-two anticliques and gives a positive answer for three Hermitian matrices of size five. The proof uses the Pauli matrices to find four variations of a candidate code whose combined curvature rules out a positive minimum. The compression theorem and its Tur\'an consequence are verified in Lean.
\end{abstract}

\section{When can a qubit be recovered?}
Consider a quantum memory with \(n\) distinguishable basis states. Its state space is the complex Hilbert space \(\C^n\). To encode a qubit, choose two orthonormal vectors in this space. After a known noise process acts, a recovery operation must restore every superposition of these vectors, including states entangled with a reference system. The question is whether some choice of the two vectors permits exact recovery.

Write \(M_n\) for the complex \(n\times n\) matrices, \(I_n\) for the identity, and \(X\dg\) for the conjugate transpose of a matrix \(X\). A quantum channel \(\mathcal N\) on an \(n\)-level system has Kraus operators \(E_1,\ldots,E_s\in M_n\). For a density matrix \(\rho\) (a positive semidefinite matrix of trace one), its output and normalization are
\[
  \mathcal N(\rho)=\sum_{a=1}^s E_a\rho E_a\dg,\qquad
  \sum_{a=1}^s E_a\dg E_a=I_n .
\]
The two columns of an encoding matrix \(Q\in\C^{n\times2}\) are the logical basis states. Thus \(Q\dg Q=I_2\), and \(P=QQ\dg\) is the orthogonal projection onto the code. The Knill--Laflamme criterion says that exact recovery is possible precisely when there are complex numbers \(c_{ab}\) such that
\begin{equation}\label{eq:KL}
 Q\dg E_a\dg E_bQ=c_{ab}I_2\qquad(1\le a,b\le s).
\end{equation}
The diagonal entries say that the overlaps between error images of a logical state are independent of which logical basis state was used. The off-diagonal entries say that error images of opposite logical basis states are orthogonal. In a system--environment description, these conditions mean that the environment receives no information about the stored qubit~\cite{knill1997theory,knill2000theory}.

Only the complex linear span \(\mathcal S=\operatorname{span}_{\C}\{E_a\dg E_b:1\le a,b\le s\}\) enters \eqref{eq:KL}. It contains \(I_n\) by normalization and is closed under adjoints because taking the adjoint interchanges \(a\) and \(b\). Such a complex subspace is called an \emph{operator system}. Write \(D=\dim_{\C}\mathcal S\). We show that \(D<n\) guarantees a correctable qubit for every channel, and give a channel with \(D=n\) for which every qubit code fails.

\section{The scalar compression theorem}\label{sec:statement}
A matrix \(A\) is Hermitian if \(A\dg=A\). Its compression to the code is the two-by-two matrix \(Q\dg A Q\). Saying that this compression is scalar means that the two logical basis states have the same expectation value of \(A\) and that the matrix element of \(A\) between them vanishes. The action of \(A\) may still carry a code state out of the code. Equivalently, \(PAP=\lambda P\) for a real number \(\lambda\).

\begin{theorem}[Common scalar compression]\label{thm:main}
Let \(m\ge0\) and \(n\ge1\) be integers. For any Hermitian matrices \(A_1,\ldots,A_m\in M_n\) with \(n\ge m+2\), there exist a rank-two orthogonal projection \(P\) and real numbers \(\lambda_1,\ldots,\lambda_m\) such that
\begin{equation}\label{eq:compression}
 PA_jP=\lambda_jP\qquad(1\le j\le m).
\end{equation}
For each \(m\), the conclusion can fail at \(n=m+1\).
\end{theorem}

The first case beyond two observables is three Hermitian matrices on five levels. The same code works for all three, including when the matrices do not commute. For general rank \(k\), \(1\le k\le n\), the set of real tuples \((\lambda_1,\ldots,\lambda_m)\) satisfying \eqref{eq:compression} for some rank-\(k\) orthogonal projection is the \emph{joint rank-\(k\) numerical range}, denoted \(\Lambda_k(A_1,\ldots,A_m)\)~\cite{choi2006higher,li2011generalized}. The theorem says exactly when its nonemptiness at rank two is guaranteed by dimension alone.

\begin{corollary}[Operator systems]\label{cor:turan}
Every operator system \(\mathcal V\subseteq M_n\) of complex dimension at most \(n-1\) has a rank-two projection \(P\) such that \(P\mathcal V P=\C P\). Here \(P\mathcal V P=\{PXP:X\in\mathcal V\}\) and \(\C P=\{cP:c\in\C\}\).
\end{corollary}
\begin{proof}
Every \(X\in\mathcal V\) is a complex linear combination of the Hermitian matrices \((X+X\dg)/2\) and \((X-X\dg)/(2i)\), where \(i^2=-1\). We can therefore extend \(I_n\) to a complex basis \(I_n,A_1,\ldots,A_m\) of Hermitian matrices, with \(m=\dim_{\C}\mathcal V-1\). Theorem~\ref{thm:main} makes every basis element scalar on the same code after compression. Since \(PI_nP=P\), the compressed space equals \(\C P\).
\end{proof}

\begin{proposition}[Sharpness and complete dephasing]\label{prop:sharp}
Let \(e_1,\ldots,e_n\) be the standard basis of \(\C^n\). The diagonal algebra \(D_n\subseteq M_n\) has complex dimension \(n\) and admits no rank-two scalar compression.
\end{proposition}
\begin{proof}
Put \(F_a=e_ae_a\dg\), the projection onto the \(a\)th basis state. If \(PF_aP\) is a scalar multiple of a rank-two projection \(P\), its rank is at most one, so it is zero. Summing over \(a\) would give \(P=0\), since \(\sum_a F_a=I_n\). Also, \(I_n,F_1,\ldots,F_{n-1}\) span \(D_n\), giving the counterexample in Theorem~\ref{thm:main}.
\end{proof}
The \(F_a\) are the Kraus operators of complete dephasing in this basis. The channel deletes all off-diagonal entries of the density matrix, so it preserves the classical populations. Its products span \(D_n\), and the proposition shows why no encoding can preserve a qubit through this noise.

\paragraph{An example with just two noise operators}
For a channel with two Kraus operators there are only four pairwise products. Thus \(D\le4\), and \emph{every such channel on five or more levels admits a perfectly correctable qubit}. Even if the two operators fail to commute, normalization leaves at most three independent Hermitian constraints besides the identity. The bound is sharp even within this family. On four levels label the system basis by \(a=1,2,3,4\). Let the environment be a qubit with basis \(\lvert0\rangle,\lvert1\rangle\), and let its four possible records be
\[
 v_1=\lvert0\rangle,\quad v_2=\lvert1\rangle,\quad
 v_3=(\lvert0\rangle+\lvert1\rangle)/\sqrt2,\quad
 v_4=(\lvert0\rangle+i\lvert1\rangle)/\sqrt2 .
\]
Couple the system to this environment by the isometry \(e_a\mapsto e_a\otimes v_a\), then discard the environment. The channel has two diagonal Kraus operators \(E_b\) with \(a\)th entry \(\langle b\mid v_a\rangle\) for \(b=0,1\). The four projectors \(v_av_a\dg\) are linearly independent: the first two give the diagonal entries and the last two supply independent real and imaginary off-diagonal parts. Consequently the four products \(E_b\dg E_c\), \(b,c\in\{0,1\}\), span \(D_4\). Indeed their diagonal entries, arranged in a four-by-four array, are the entries of the four independent projectors, up to transposition. Proposition~\ref{prop:sharp} rules out a qubit code.

A useful special case is a random choice between two unitaries \(U\) and \(V\). The Kraus products then lie in the span of \(I_n,U\dg V,V\dg U\), so four levels already suffice. Choi, Kribs and {\.{Z}}yczkowski constructed qubit codes for this noise model~\cite{choi2006codes}. The four-level example above shows what changes when the two Kraus operators are arbitrary.

\paragraph{Quantum graphs and earlier bounds}
An operator system is a finite-dimensional model of a quantum graph~\cite{duan2013zero,weaver2017ramsey}. A rank-\(k\) projection \(P\) with \(P\mathcal V P=\C P\) is called a \emph{quantum \(k\)-anticlique}. For an integer \(k\ge1\), Weaver's lower quantum Tur\'an number \(\Tdown(n,k)\) is the least complex dimension of an operator system in \(M_n\) without a \((k+1)\)-anticlique~\cite{weaver2019turan}. Corollary~\ref{cor:turan} and Proposition~\ref{prop:sharp} give
\[
                  \Tdown(n,1)=n\qquad(n\ge1).
\]
This proves the \(k=1\) case of Weaver's conjecture \(\Tdown(n,k)=\lceil n/k\rceil\), where \(\lceil x\rceil\) is the least integer at least \(x\). Allen and Kornell established the case \(n=4\)~\cite{allen2025quantum}. For two Hermitian matrices the threshold \(n=4\) also follows by combining them into one complex matrix and applying Li, Poon and Sze~\cite{li2009condition}. Sze singled out \(n=5,6\) for triples of Hermitian matrices~\cite{sze2011operator}.

Zhang's preprint~\cite{zhang2026} gives a variational bound for an operator system of dimension \(D\): a rank-\(k\) scalar compression exists for \(k\ge2\) when \(n\ge Dk-1\). Both arguments minimize the squared traceless parts of the compressions and use a sum of second variations. At rank two, Zhang's condition is \(n\ge2D-1\). The quaternionic directions used below give \(n\ge D+1\), the sharp threshold. For \(D=4\) these conditions give seven and five levels, respectively.

\paragraph{Two further forms}
If \(T_1,\ldots,T_r\in M_n\) are arbitrary complex matrices and \(n\ge2r+2\), Theorem~\ref{thm:main} applies to their \(2r\) Hermitian real and imaginary parts. Consequently there is a single rank-two \(P\) with \(PT_\ell P\in\C P\) for every \(1\le\ell\le r\).

For commuting Hermitian matrices, Radon's theorem gives a geometric proof~\cite{radon1921mengen}. In a common eigenbasis let \(x_a\in\R^m\) list the eigenvalues of \(A_1,\ldots,A_m\) on \(e_a\). Among \(m+2\) points there are two disjoint index sets \(J_0,J_1\) whose convex hulls meet. Choose weights \(p_a\ge0\) on each set that sum to one there and give the same weighted mean of the \(x_a\). The two vectors \(\sum_{a\in J_b}\sqrt{p_a}\,e_a\), \(b=0,1\), have disjoint support and equal expectations for every \(A_j\). They are the desired logical basis. For a noncommuting family a common eigenbasis need not exist. The following proof varies the code itself.

\section{How to vary a candidate code}\label{sec:prelim}

The two diagonal entries and the off-diagonal entry of each compressed observable test whether the candidate logical states can be distinguished. Removing the scalar part keeps just that distinction. We minimize its squared size and show that any positive minimum admits a direction of decreasing error.

\paragraph{Measuring the deviation from a scalar} From now on \(I\) denotes the identity of the size required by the surrounding matrices. We write \(\tr\) for the trace, \(\Rea\) for the real part, and use \(\R\) and \(\C\) for the real and complex numbers. We write $X\dg$ for the conjugate transpose, $\ip XY=\Rea\tr(X\dg Y)$ for the real Frobenius inner product on complex matrices of a fixed size, and $\|X\|$ for the corresponding norm. For $M\in M_2(\C)$ let $\tl(M)=M-\tfrac12\tr(M)I$ be its traceless part. Let
\[
\mathcal F_n=\{Q\in\C^{n\times2}: Q\dg Q=I\}
\]
be the compact set of orthonormal two-frames in $\C^n$, and define
\begin{equation}\label{eq:f}
f(Q)=\sum_{j=1}^m\big\|\tl(Q\dg A_jQ)\big\|^2 .
\end{equation}
Then $f(QU)=f(Q)$ for every unitary $U\in M_2$ (a change of logical basis), and $f(Q)=0$ exactly when $Q\dg A_jQ=\lambda_jI$ for all $j$. In that case $P=QQ\dg$ satisfies $PA_jP=Q(Q\dg A_jQ)Q\dg=\lambda_jP$, and each $\lambda_j$ is real because $A_j$ is Hermitian. So Theorem~\ref{thm:main} says that $f$ has a zero on $\mathcal F_n$. We use repeatedly that a traceless Hermitian $K\in M_2(\C)$ satisfies
\begin{equation}\label{eq:Ksq}
K^2=\tfrac12\|K\|^2I .
\end{equation}
Indeed its two real eigenvalues are opposites, so their squares are equal and sum to the squared Frobenius norm.

\paragraph{Four rotations of the logical basis} The three Pauli matrices are
\[
\sigma_1=\begin{pmatrix}0&1\\1&0\end{pmatrix},\qquad
\sigma_2=\begin{pmatrix}0&-i\\i&0\end{pmatrix},\qquad
\sigma_3=\begin{pmatrix}1&0\\0&-1\end{pmatrix}.
\]
Multiplication by \(i\) gives three unitary matrices. Together with the identity they form the set $\units=\{I,\,i\sigma_1,\,i\sigma_2,\,i\sigma_3\}$.

\begin{lemma}\label{lem:quat}
Let $\Ha=\operatorname{span}_\R\units\subseteq M_2(\C)$.
\begin{enumerate}
\item[(a)] With the bar denoting complex conjugation, the matrix form is \[\Ha=\left\{\begin{pmatrix}\alpha&\beta\\-\bar\beta&\bar\alpha\end{pmatrix}:\alpha,\beta\in\C\right\}.\] It is closed under products and adjoints, and $h\dg h=hh\dg=(|\alpha|^2+|\beta|^2)I$. In particular every nonzero $h\in\Ha$ is invertible with $h^{-1}\in\Ha$, so $\Ha$ is a copy of the quaternions.
\item[(b)] If $K\in M_2(\C)$ is traceless and Hermitian, then $iK\in\Ha$.
\item[(c)] For every $K\in M_2(\C)$,
\begin{equation}\label{eq:average}
\sum_{u\in\units}uKu\dg=K+\sum_{k=1}^3\sigma_kK\sigma_k=2\tr(K)\,I .
\end{equation}
\item[(d)] For every $p\ge1$, right multiplication makes $\C^{p\times2}$ a right $\Ha$-module of real dimension $4p$, and $\ip{Xh}{Z}=\ip{X}{Zh\dg}$ for $X,Z\in\C^{p\times 2}$ and $h\in\Ha$. In particular $\|Xu\|=\|X\|$ for $u\in\units$.
\end{enumerate}
\end{lemma}

\begin{proof}
(a) A real combination $aI+b\,i\sigma_1+c\,i\sigma_2+d\,i\sigma_3$ has the stated form with $\alpha=a+id$ and $\beta=c+ib$. Matrix multiplication and conjugate transposition give (a). (b) Write $K=\begin{pmatrix}a&b\\\bar b&-a\end{pmatrix}$ with \(a\in\R\) and \(b\in\C\). Then $iK$ has the form in (a) with $\alpha=ia$ and $\beta=ib$. (c) Both sides are linear in $K$, so it suffices to check the four matrix units \(E_{ab}\), whose only nonzero entry is a one in row \(a\), column \(b\). For example, with $E_{11}$ the left side is $E_{11}+E_{22}+E_{22}+E_{11}=2I$, and with $E_{12}$ it is $E_{12}+E_{21}-E_{21}-E_{12}=0$. (d) The identity is $\Rea\tr(h\dg X\dg Z)=\Rea\tr(X\dg Zh\dg)$, which holds by cyclicity of the trace.
\end{proof}

\paragraph{Second-order expansion} Fix $Q\in\mathcal F_n$ and complete it to a unitary $[Q\ Q_\perp]$ with $Q_\perp\in\C^{n\times(n-2)}$. Put $\lambda_j=\tfrac12\tr(Q\dg A_jQ)$ and
\begin{align*}
K_j&=Q\dg A_jQ-\lambda_jI,\qquad R_j=Q_\perp\dg A_jQ,\\
D_j&=Q_\perp\dg(A_j-\lambda_jI)Q_\perp .
\end{align*}
Here $K_j$ is a traceless Hermitian $2\times2$ matrix, $R_j$ is $(n-2)\times2$, and $D_j$ is Hermitian of size $n-2$. Write \(f_0=f(Q)=\sum_j\|K_j\|^2\) for the loss at this frame. Here and below a sum over \(j\) runs from \(1\) to \(m\).

\begin{lemma}\label{lem:expansion}
For $Y\in\C^{(n-2)\times2}$ and $t\in\R$, put $Q(t)=(Q+tQ_\perp Y)(I+t^2Y\dg Y)^{-1/2}$. Then $Q(t)\in\mathcal F_n$ and
\[
f(Q(t))=f_0+2t\,g(Y)+t^2q(Y)+O(t^3),
\]
where the expansion is as \(t\to0\) with \(Y\) fixed. The notation \(O(t^3)\) denotes a remainder bounded in norm by a constant times \(|t|^3\) near zero. With $B_j=Y\dg R_j+R_j\dg Y$, the coefficients are
\begin{align}
g(Y)&=\sum_j\ip{K_j}{B_j}=2\Big\langle Y,\sum_jR_jK_j\Big\rangle,\label{eq:g}\\
q(Y)&=\sum_j\|\tl(B_j)\|^2-f_0\,\|Y\|^2\nonumber\\
&\quad+2\sum_j\Rea\tr(K_jY\dg D_jY) .\label{eq:q}
\end{align}
\end{lemma}

\begin{proof}
Let $Z=Q+tQ_\perp Y$ and $G=Z\dg Z=I+t^2Y\dg Y$. The matrix \(G\) is positive definite, and \(G^{-1/2}\) is the inverse of its positive square root. Thus $Q(t)=ZG^{-1/2}$ satisfies $Q(t)\dg Q(t)=I$. A direct computation gives
\[
Z\dg(A_j-\lambda_jI)Z=K_j+tB_j+t^2Y\dg D_jY .
\]
Since $G^{-1/2}=I-\tfrac12t^2W+O(t^4)$ with $W=Y\dg Y$, conjugation gives
\begin{align*}
Q(t)\dg A_jQ(t)-\lambda_jI&=G^{-1/2}\,Z\dg(A_j-\lambda_jI)Z\,G^{-1/2}\\
&=K_j+tB_j+t^2E_j+O(t^3),
\end{align*}
with $E_j=Y\dg D_jY-\tfrac12(WK_j+K_jW)$. Hence $f(Q(t))=\sum_j\|K_j+t\,\tl(B_j)+t^2\tl(E_j)\|^2+O(t^3)$. Since $K_j$ is traceless, $\ip{K_j}{\tl X}=\ip{K_j}{X}$ for every $X$. Expanding the squared norm therefore gives the $t$-coefficient $2\ip{K_j}{B_j}$ and the $t^2$-coefficient $\|\tl B_j\|^2+2\ip{K_j}{E_j}$. By \eqref{eq:Ksq},
\begin{align*}
\ip{K_j}{WK_j+K_jW}&=2\Rea\tr(K_j^2W)\\
&=\|K_j\|^2\tr W=\|K_j\|^2\|Y\|^2 .
\end{align*}
Hence $2\ip{K_j}{E_j}=2\Rea\tr(K_jY\dg D_jY)-\|K_j\|^2\|Y\|^2$, and summing over $j$ gives \eqref{eq:q}. Finally, $\ip{K_j}{Y\dg R_j}=\Rea\tr(K_jY\dg R_j)=\ip{Y}{R_jK_j}$, and $\ip{K_j}{R_j\dg Y}$ is equal to the same number, which gives the second form of $g$ in \eqref{eq:g}.
\end{proof}

\section{Proof of Theorem~\ref{thm:main}}\label{sec:proof}

The function $f$ is continuous on the compact set $\mathcal F_n$, so it attains its minimum at some $Q$. If \(m=0\), any two-frame gives the result. Assume \(m\ge1\) and suppose, for contradiction, that \(f_0=f(Q)>0\). We use the notation of Lemma~\ref{lem:expansion}.

\paragraph{Stationarity gives a linear relation} Since $Q$ is a minimiser and $Q(t)\in\mathcal F_n$, Lemma~\ref{lem:expansion} gives $g(Y)=0$ and $q(Y)\ge0$ for every $Y\in\C^{(n-2)\times2}$. By \eqref{eq:g}, the first condition says
\begin{equation}\label{eq:first}
\sum_{j=1}^mR_jK_j=0 .
\end{equation}

\paragraph{A dimension count leaves a quaternionic line} Put $r_j=-iR_j$ and $\kappa_j=iK_j$. By Lemma~\ref{lem:quat}(b), $\kappa_j\in\Ha$, and $r_j\kappa_j=R_jK_j$, so \eqref{eq:first} reads
\[
\sum_{j=1}^m r_j\kappa_j=0 .
\]
Since $f_0>0$, some $K_{j_0}$ is nonzero, so $\kappa_{j_0}$ is invertible in $\Ha$ and
\[
r_{j_0}=-\sum_{j\ne j_0}r_j\,\kappa_j\kappa_{j_0}^{-1} .
\]
Let $U=\sum_jr_j\Ha$ be the right $\Ha$-submodule of $\C^{(n-2)\times2}$ generated by $r_1,\dots,r_m$. The displayed relation eliminates \(r_{j_0}\). Thus \(U\) is generated by the $m-1$ elements $r_j$ with $j\ne j_0$, so $\dim_\R U\le4(m-1)$. Since $n\ge m+2$, this is less than $4(n-2)=\dim_\R\C^{(n-2)\times2}$. So the real orthogonal complement $U^\perp$ is nonzero. It is again a right $\Ha$-submodule: if $Y\in U^\perp$, $h\in\Ha$ and $x\in U$, then $\ip{Yh}{x}=\ip{Y}{xh\dg}=0$ by Lemma~\ref{lem:quat}(d), because $xh\dg\in U$.

\paragraph{The first-order changes are scalar} Let $Y\in U^\perp$ and let $S\in M_2(\C)$ be traceless and Hermitian. Then $R_jS=r_j(iS)$ with $iS\in\Ha$, so $R_jS\in U$, and
\[
\ip{S}{B_j}=\ip{S}{Y\dg R_j}+\ip{S}{R_j\dg Y}=2\ip{Y}{R_jS}=0 .
\]
The Hermitian matrix $B_j=Y\dg R_j+R_j\dg Y$ is therefore orthogonal to every traceless Hermitian matrix. So $\tl(B_j)=0$ and the first sum in \eqref{eq:q} vanishes: for $Y\in U^\perp$,
\begin{equation}\label{eq:qU}
q(Y)=2\sum_j\Rea\tr(K_jY\dg D_jY)-f_0\,\|Y\|^2 .
\end{equation}

\paragraph{Four directions force descent} Pick $w\in U^\perp$ with $\|w\|=1$. For each $u\in\units$, the direction $wu$ lies in $U^\perp$ and has norm one. By \eqref{eq:qU}, cyclicity of the trace and \eqref{eq:average},
\begin{align*}
\sum_{u\in\units}q(wu)&=2\sum_j\Rea\tr\Big(w\dg D_jw\sum_{u\in\units}uK_ju\dg\Big)-4f_0\\
&=2\sum_j\Rea\tr\big(w\dg D_jw\cdot2\tr(K_j)I\big)-4f_0\\
&=-4f_0 ,
\end{align*}
since each $K_j$ is traceless. So $q(wu)<0$ for some $u\in\units$, which contradicts the necessary condition \(q(Y)\ge0\) at a minimum. Hence $\min f=0$, and Theorem~\ref{thm:main} follows. \qed

The four quadratic coefficients sum to \(-4f_0\) and their mean is \(-f_0\). The ordinary second derivative along each curve is \(2q(wu)\). The argument applies at any stationary frame with positive loss, so every local minimum has zero loss under the theorem's dimension hypothesis. This observation alone gives no iteration bound for a numerical search.

\section{Verification and scope}
The mathematical result is an existence guarantee. For a given physical channel the encoding and the recovery generally depend on its Kraus operators. The proof identifies a descent direction at every positive stationary point. Its dimension count uses a special property of a qubit: multiplying a traceless Hermitian two-by-two matrix by \(i\) produces a quaternion, and every nonzero quaternion has an inverse. The same invertibility fails at higher rank, where a nonzero traceless Hermitian matrix can have a zero eigenvalue.

The Lean~4 development uses Mathlib~\cite{demoura2021lean,mathlib2020}. It proves Theorem~\ref{thm:main} in both frame and projection form, including real compression values for Hermitian inputs. It also proves the operator-system corollary, the diagonal obstruction and the lower quantum Tur\'an formula. The Knill--Laflamme application, the two-Kraus example, the reduction for arbitrary complex matrices, and the statement about all local minima are mathematical deductions in the text. These deductions lie outside the formal theorem statements.

The formal proof uses the same loss as the paper. It clears the positive Gram determinant from the variation inequality so that Lean can compare polynomial coefficients. It also works with perturbations \(Z\in\C^{n\times2}\) satisfying \(Q\dg Z=0\) directly. This removes the choice of \(Q_\perp\) and adds \(Q\) and \(iQ\) to the list of quaternionic generators. The resulting dimension inequality is again \(n\ge m+2\).

\paragraph{Availability of the proof}
The code repository~\cite{liu2026code} contains the Lean proof and exact checks for the four-level channel example. The formalization uses Lean and Mathlib 4.36.0 and builds with \texttt{lake build Anticlique}. Its axiom checks for the main results list propositional extensionality, classical choice and soundness of quotients. The proof has no admitted lemmas.

\section*{Declaration of generative AI use}
The author used Claude (Anthropic) in developing the proof and its Lean formalization, and Codex (OpenAI) in checking the source, reviewing the literature and revising the exposition.

\bibliographystyle{elsarticle-num}
\bibliography{refs}
\end{document}